\documentclass[11pt,a4paper]{article}
\usepackage{jheppub}
\usepackage{dsdshorthand}
\usepackage{amsmath,amssymb,amsfonts,mathtools}
\usepackage{booktabs}
\usepackage{enumitem}
\usepackage{xcolor}
\usepackage{tikz}
\usepackage{graphicx}
\usepackage{cleveref}
\usepackage{slashed}

\numberwithin{equation}{section}

\newcommand{\bea}{\begin{equation}\begin{aligned}}
\newcommand{\eea}[1]{\label{#1}\end{aligned}\end{equation}}
\newcommand{\beq}{\begin{equation}}
\newcommand{\eeq}{\end{equation}}

\title{AdS Virasoro-Shapiro from the Worldsheet}
\author{Luis F. Alday$^\lambda$, Tobias Hansen$^\theta$}
\affiliation{${}^\lambda$Mathematical Institute, University of Oxford,
Woodstock Road, Oxford, OX2 6GG, UK\\
$^\theta$Department of Mathematical Sciences, Durham University,
Stockton Road, Durham, DH1 3LE, UK}
\emailAdd{luis.alday@maths.ox.ac.uk}
\emailAdd{tobias.p.hansen@durham.ac.uk}

\abstract{Very recently the pure spinor superstring was established as a worldsheet framework for the computation of holographic correlators on $AdS_5 \times S^5$. In this letter we show how AdS string amplitudes around flat space arise from this framework, making their worldsheet representation manifest. Crucial to our construction is the computation of vertex operators in the Harnad-Shnider gauge, which drastically simplifies the computation. We focus on the worldsheet contributions that give, at each order in the curvature expansion, the leading transcendental piece of the amplitude. Our results are valid for any multiplicity and to all orders in the curvature expansion. For the four-point amplitude we find perfect agreement with the  AdS Virasoro-Shapiro amplitude computed by indirect means.}

\begin{document}
\maketitle

\section{$AdS$ amplitudes from pure spinors}

The pure spinor formalism has been known to provide a covariant description of type IIB super-strings on $AdS_5 \times S^5$ for a quarter of a century \cite{Berkovits:2000fe}. Only very recently, however, this formalism was turned into a framework for the computation of amplitudes. The two basic ingredients that made this possible were the explicit construction of general half-BPS vertex operators  \cite{Fleury:2021ieo,Fleury:2026xpg} and the explicit construction of the zero mode measure \cite{Alday:2026xfe}. In particular, in \cite{Alday:2026xfe}, lower point amplitudes (two- and three-point functions) were considered. In this letter we will consider amplitudes of general multiplicity around flat space, to arbitrary order in the curvature expansion. 
We will also leverage the fact that certain worldsheet contributions - which we compute exactly - capture fully the leading transcendental piece at each order in the curvature expansion, in a precise sense, to be explained below.\footnote{In the usual representation given in \cite{Alday:2023jdk,Alday:2023mvu} the $AdS$ VS amplitude contains only highest weight transcendental terms at each order. The integrand however, displays unphysical poles in the Mandelstam variables. For comparison with the pure spinor results, we need another representation, related to that of \cite{Alday:2023jdk,Alday:2023mvu}  by integration by parts. This introduces lower weight components.}
Taking the flat space limit at the level of the vertex operators is made possible by expressing them in Harnad-Shnider gauge, which we do in appendix \ref{vertex_appendix}.

 \subsection{From correlators to $AdS$ amplitudes}

In the pure spinor formalism for $AdS_5 \times S^5$, vertex operators are labelled by a boundary point, a polarisation vector and the dimension of the corresponding operator. An $n$-point amplitude is given by a correlator $\Phi_{\Delta_1 \cdots \Delta_n}(P_1,\cdots,P_n)$, where the dependence on the polarisations is left implicit as it will play no role in the discussion below. This correlator should coincide with the corresponding correlator in planar ${\cal N}=4$ SYM. In particular this correlator, as computed by pure spinors, should be related to the AdS Virasoro-Shapiro amplitude, as computed by \cite{Alday:2023jdk,Alday:2023mvu}, via two integral transforms \cite{Penedones:2010ue}. The pure spinor computation involves an integral over the zero modes. These zero modes involve in particular an $AdS_{d+1}$ bulk point. As we will see below, the integration over this zero mode is basically identical to the integral transforms defining $AdS$ amplitudes in terms of correlators. See \cite{Penedones:2010ue} for a related discussion. We start by setting up the notation. We consider $AdS_{d+1}$ space in embedding coordinates, such that 
\begin{equation}
X^2=-R^2,~~~P^2=0,~~~ P \sim \lambda P,
\end{equation}
with $X$ a point in the bulk and $P$ a point in the boundary. Each vertex operator contains a factor $(-2P_i \cdot X)^{-\Delta_i}$ which we write as
\begin{equation}
\frac{1}{(-2 P_i \cdot X)^{\Delta_i}} = \frac{1}{\Gamma(\Delta_i)} \int_0^\infty \frac{dt_i}{t_i} t_i^{\Delta_i} e^{2 t_i P_i \cdot X}.
\label{schwinger}
\end{equation}
This suggests writing the correlator arising from the worldsheet as
\begin{equation}
\Phi_{\Delta_1 \cdots \Delta_n}(P) =  \frac{1}{\prod_{i} \Gamma(\Delta_i)}\int_{AdS_{d+1}} dX  \int_0^\infty \prod_{i} \frac{dt_i}{t_i} t_i^{\Delta_i} e^{2 t_i P_i \cdot X} F(t,X,P),
\end{equation}
where $X \in AdS_{d+1}$ is the bulk point zero-mode, $t$ denotes the collection of variables $t_i$ and $P$ the collection of boundary points $P_i$. $F(t,X,P)$ is obtained from the pure spinor computation after taking the OPE among the non-zero modes and integrating over all zero-modes except the bulk point in $AdS$. Let us consider the integral over the bulk point. The master integral is of the form
\begin{equation} 
\int_{AdS_{d+1}} dX e^{2 Q \cdot X} = \pi^h R^{d+1} \int_0^\infty \frac{d\beta}{\beta} \beta^{-h} e^{-\beta+R^2 Q^2/\beta},~~~h=d/2.
\end{equation}
More general integrals containing powers of $X$ can be obtained by taking derivatives w.r.t. $Q$ on both sides. We then obtain
\begin{equation}
\Phi_{\Delta_1 \cdots \Delta_n}(P) =  \frac{\pi^h R^{d+1}}{\prod_{i} \Gamma(\Delta_i)} \int_0^\infty \frac{d\beta}{\beta} \beta^{-h} e^{-\beta} \int_0^\infty F[t,\frac{\partial_Q}{2},P] \prod \frac{dt_i}{t_i} t_i^{\Delta_i}  e^{R^2 Q^2/\beta},~~~ Q = \sum_i t_i P_i
\label{corrprescaling}
\end{equation}
Next we rescale the variables $t_i=t'_i \frac{\sqrt{\beta}}{R}$ and remove the primes. Note that under this rescaling $Q \to \frac{\sqrt{\beta}}{R} Q$. We obtain 
\begin{equation}
\Phi_{\Delta_1 \cdots \Delta_n}(P) = \frac{\pi^h R^{d+1- \sum \Delta_i}}{\prod_{i} \Gamma(\Delta_i)} \int_0^\infty \frac{d\beta}{\beta} \beta^{-h+\frac{1}{2}\sum \Delta_i} e^{-\beta}  \int_0^\infty F[\frac{\sqrt{\beta}}{R}t,\frac{R}{2 \sqrt{\beta}} \partial_Q,P] \prod \frac{dt_i}{t_i} t_i^{\Delta_i}  e^{Q^2},
\label{rescaled}
\end{equation}
In order to proceed we need to make assumptions on $F[t,X,P]$. Assume first $F[t,X,P]=1$. Writing $Q^2 = -\sum_{i<j} P_{ij} t_i t_j$, with $P_{ij}=-2 P_i \cdot P_j$ we can use Symanzik's formula
\begin{equation}
\int_0^\infty \prod \frac{dt_i}{t_i} t_i^{\Delta_i}  e^{-\sum_{i<j} P_{ij} t_i t_j} = \frac{1}{2} \int [d\delta] \prod_{i<j}\Gamma[\delta_{ij}] P_{ij}^{-\delta_{ij}},~~~\sum_{j \neq i} \delta_{ij}= \Delta_i,
\end{equation}
to find
\begin{equation}
\Phi^{(0)}_{\Delta_1 \cdots \Delta_n}(P) = \frac{1}{2} \frac{\pi^h R^{d+1- \sum \Delta_i}}{\prod_{i} \Gamma(\Delta_i)} \int_0^\infty \frac{d\beta}{\beta} \beta^{-h+\frac{1}{2}\sum \Delta_i} e^{-\beta} \int [d\delta] \prod_{i<j}\Gamma[\delta_{ij}] P_{ij}^{-\delta_{ij}}.\label{phi0}
\end{equation}
Let us recast this result in terms of an $AdS$ amplitude, obtained from the correlator via two integral transforms. The first transform defines the Mellin amplitude $M(\delta_{ij})$.
\begin{equation}
\Phi_{\Delta_1 \cdots \Delta_n}(P) \equiv \int [d\delta] \prod_{i<j}\Gamma[\delta_{ij}] P_{ij}^{-\delta_{ij}} M(\delta_{ij}),~~~\sum_{j \neq i} \delta_{ij}= \Delta_i.
\end{equation}
Here it is important that the Mellin amplitude is defined with precisely this prefactor and the Mellin variables $\delta_{ij}$ satisfy the above constraint, since the dimensions $\Delta_i$ are part of the external data labelling the amplitude. The $AdS$  amplitude $A(S)$ is then given in terms of a Borel transform
\begin{equation}
M(\delta_{ij}) \equiv {\cal N}  \int_0^\infty \frac{d\beta}{\beta} \beta^{-h+\frac{1}{2}\sum \Delta_i} e^{-\beta} A(\kappa \beta \delta_{ij}),
\end{equation}
where ${\cal N} ,\kappa$ are constants to be fixed momentarily. We take these two integral transforms as the definition of the $AdS$ amplitude $A(S)$, given a correlator. Comparing with (\ref{phi0}) we learn
\begin{equation}
F[t,X,P]=1 ~~~\to~~~ {\cal N} A^{(0)}(S)  = \frac{1}{2} \frac{\pi^h R^{d+1- \sum \Delta_i}}{\prod_{i} \Gamma(\Delta_i)}. 
\end{equation}
We choose the normalisation such that $A^{(0)}(S)=1$. Next we consider $F(t,X,P) = \frac{P_i \cdot P_j}{(P_i \cdot X)(P_j \cdot X)}$, with $i \neq j$. Choosing $\kappa=\frac{1}{2R^2}$ makes the corresponding $AdS$ amplitude independent of $R$ and we obtain
\begin{equation}
F[t,X,P]=\frac{P_i \cdot P_j}{(P_i \cdot X)(P_j \cdot X)} ~~~\to~~~ A(S)= -\frac{4}{\Delta^2} S_{ij} 
\end{equation}
where we have assumed $\Delta_i=\Delta$ for all $i$. The value of $\kappa$ implies that the regime relevant for flat space is $\delta_{ij} \sim R^2$. Finally, we can consider insertions of the type $F(t,X,P)= (t_i P_i \cdot X)^m$. This produces amplitudes $A(S)$ which are independent of $R$. 

\subsection{Koba-Nielsen}

Let us now show how the usual Koba-Nielsen factor arises from the pure spinor computation. The $AdS_5 \times S^5$ vertex operators in the Harnad-Shnider gauge are constructed in appendix \ref{vertex_appendix} and have the structure
\begin{equation}
V = \frac{(y \cdot Y)^{\Delta}}{\Gamma(\Delta)} \int_0^\infty \frac{dt}{t} t^{\Delta} \, e^{2 t P \cdot X} \, V^{flat} \left( \lambda, \theta; p,\tilde Y \right) \left( 1+ O\big( \sqrt{\alpha'}/R \big) \right).
\label{Vleading}
\end{equation}
Here $V^{flat} \left( \lambda, \theta; p,\tilde Y \right)$ is the flat space vertex operator. It depends polynomially on 
$p=2 t P$, which plays the role of the flat-space momentum. A string of such vertex operators will then have the prefactor
\begin{equation}
\prod_i V(z_i) = \prod_i e^{2 t_i P_i \cdot X(z_i)} \times \left(\text{Polynomial in $t_i,X_i,P_i$} \right).
\label{vertexexp}
\end{equation}
At a bulk zero-mode $X^2=-R^2$ we introduce non-zero mode tangent fluctuations $\xi(z)$
\begin{equation}
X(z) = X \sqrt{1+\frac{\xi(z)^2}{R^2}}+\xi(z),~~~X \cdot \xi(z)=0.
\end{equation}
The OPE between tangent fluctuations is given by\footnote{This normalisation will make comparison with the literature simpler.}
\begin{equation}
\langle \xi^A(z) \xi^B(w) \rangle =- \frac{\alpha'}{2} \left(\eta^{AB} + \frac{X^A X^B}{R^2} \right)\log|z-w|^2.
\end{equation}
Expanding $X(z)=X+\xi(z)+\cdots$ inside the exponentials in (\ref{vertexexp}) we see the OPEs among the non-zero modes produce the factor
\begin{equation}
F_{KN}(t,X,P) = \exp \left[-2 \alpha' \sum_{i<j} t_i t_j\left( P_i \cdot P_j + \frac{(P_i \cdot X)(P_j \cdot X)}{R^2} \right)\log|z_i-z_j|^2\right]
\end{equation}
Let us consider first this factor at leading order in the curvature expansion
\begin{equation}
F^{(0)}_{KN}(t,P) = \exp \left[-2 \alpha' \sum_{i<j} t_i t_j P_i \cdot P_j \log|z_i-z_j|^2\right].
\end{equation}
Inserting $F^{(0)}_{KN}(t,P) $ into (\ref{rescaled}) we obtain
\begin{equation}
\Phi^{(0)}_{KN}({\bf P}) = 2  {\cal N}  \int_0^\infty \frac{d\beta}{\beta} \beta^{-h+\frac{1}{2}\sum \Delta_i} e^{-\beta}  \int_0^\infty \prod \frac{dt_i}{t_i} t_i^{\Delta_i}  e^{-\sum_{i<j} P_{ij} t_i t_j}e^{\alpha'  \sum_{i<j}\log|z_i-z_j|^2t_i t_j \frac{\beta}{R^2} P_{ij}},
\end{equation}
so that after using Symanzik's formula we get 
\begin{equation}
\Phi^{(0)}_{KN}({\bf P}) =  {\cal N}  \int_0^\infty \frac{d\beta}{\beta} \beta^{-h+\frac{1}{2}\sum \Delta_i} e^{-\beta} \int [d\delta] \prod_{i<j}\Gamma[\delta_{ij}] P_{ij}^{-\delta_{ij}} \left(1- \alpha' \beta \frac{\log|z_i-z_j|^2}{R^2} \right)^{-\delta_{ij}}.
\end{equation}
The relevant regime for the flat space limit is $R \to \infty$ with $\delta_{ij} = R^2 \hat \delta_{ij}$ and $ \hat \delta_{ij}$ fixed. We obtain
\begin{equation}
\left(1- \alpha' \beta \frac{\log|z_i-z_j|^2}{R^2} \right)^{-\delta_{ij}} = e^{ \alpha' \beta \hat \delta_{ij} \log|z_{ij}|^2}\left(1+\frac{\alpha'^2 \beta^2 \hat \delta_{ij}}{2R^2} \log^2|z_{ij}|^2+\cdots  \right)
\label{KNe}
\end{equation}
The leading order term can then be matched directly with the definition of the $AdS$ amplitude $A(S)$ in terms of the Mellin amplitude. We get, on the nose
\begin{equation}
A^{(0)}_{KN}(S) =  \prod_{i<j} e^{2 \alpha' S_{ij} \log|z_{ij}|^2}
\end{equation}
which is precisely the Koba-Nielsen factor. 

The following comment is in order. The pure spinor computation actually produces $h_{ps}(t,P,X,z,\bar z) \times F^{(0)}_{KN}(t,P) $, where $h_{ps}(t,P,X)$ is a degree two polynomial in $t,P,X$ and degree four in the polarisation vectors, see appendix \ref{flat_amp_appendix}. For the four-point amplitude one can make a choice of the polarisations such that $h_{ps}(t,P,X)$ is very simple, actually, integration by parts in the worldsheet variable transforms this into a monomial $h_{ps}(t,P,X)=( t_1 t_3 P_{13})^2$. This factor can be plugged into the formulas above and we recover  $(S+T)^2 A^{(0)}_{KN,4}(S,T) $, which is the flat space amplitude in this chosen polarisation. Exactly the same procedure applies to all curvature corrections computed below. At a given order, integration by parts produces single-valued multiple polylogs (SVMPLs) of lower than maximal weight, but our computation is blind to such terms.  

\subsection{Curvature corrections}
We will now compute curvature corrections to the flat space Koba-Nielsen factor. There are many sources of such corrections. We will focus on the contributions that lead to maximal transcendental weight at each order in the curvature expansion, {\it i.e.} weight $3k$ at order $k$. In particular we ignore curvature corrections to the vertex operators and quantum corrections to the worldsheet OPEs.\footnote{For example, loops in the worldsheet are not expected to generate three extra logarithms per extra perturbative order in $\alpha'/R^2$. In the same way $AdS$ corrections to the vertex operator are expected to provide only two extra logarithms.} These contributions are important, and needed for a full match. There are three sources of corrections relevant for our computation. First, we need to consider the full $F_{KN}(t,X,P)$ computed above. Second, we need to include the contribution from the quartic vertex, discussed in detail in appendix \ref{quartic_appendix}, and third the contribution from corrections to the punctures, discussed in detail in appendix \ref{puncture_appendix}. At each step of the computation below only the highest transcendental weight, at each order in the curvature expansion, is kept. All in all, we need to consider the factor\footnote{Again, the pure spinor computation produces this times a prefactor, but by IBP we can transform that prefactor into $(t_1 t_3 P_{13})^2$.}
\bea
F^{full}_{KN}({\bf P},X) = F^{(0)}_{KN}({\bf P}) &\times  \exp \left[-2 \alpha' \sum_{i<j} t_i t_j \frac{(P_i \cdot X)(P_j \cdot X)}{R^2} \log|z_i-z_j|^2\right] \times \\
 &\times \left(1+ \frac{\alpha'}{R^2}{\cal V}^{quartic} + \frac{1}{2} \left( \frac{\alpha'}{R^2} \right)^2 \left({\cal V}^{quartic}\right)^2+\cdots   \right) \times  \\
 &\times \left(1+ \frac{\alpha'}{R^2}{\cal V}^{punct.} + \frac{1}{2} \left( \frac{\alpha'}{R^2} \right)^2 \left({\cal V}^{punct.}\right)^2+\cdots \right) ,
\eea{fullKN}
where the contributions ${\cal V}^{quartic},{\cal V}^{punct.} $ are computed in the appendices and are given by
\begin{equation}
{\cal V}^{quartic} = \frac{1}{4} \alpha'^2 \sum_{i <j,k<l} (t_i t_j P_{ij})(t_k t_l P_{kl}) I_{ij,kl},\quad {\cal V}^{punct.} = - \alpha' \sum_a t_a P_a \cdot X \sum_{\substack{b<c \\ b,c \neq a}} t_b t_c P_{bc} L_{ab} L_{ac}
\end{equation}
where $I_{ij,kl}$ only depends on the locations $z_{i},z_j,z_k,z_l$ and is given in appendix \ref{quartic_appendix} and we have introduced the shorthand notation $L_{ab} = \log |z_a-z_b|^2$. The strategy now is simple. Expanding the exponential in (\ref{fullKN}) in a large $R$ expansion, we always obtain, term by term, a polynomial dependence on the bulk point $X$ and the boundary points, through products $t_i P_i \cdot X$ and $t_i t_j P_{ij}$. It is then in principle straightforward to plug this into (\ref{rescaled}) and compute the resulting corrections to $A^{(0)}_{KN}(S)$. The answer can be written as 
\begin{equation}
A_{KN}(S) = A^{(0)}_{KN}(S) \times \left(1+ \frac{\alpha'}{R^2} {\cal C}_1(S,z) + \left( \frac{\alpha'}{R^2} \right)^2 {\cal C}_2(S,z)+\cdots \right)
\end{equation}
Keeping only the leading transcendental piece in each correction we obtain
\begin{equation}
\begin{aligned}
\mathcal C_1^{[3]}(S,z)
={}& \frac{1}{2}\Bigg[
  \left(\sum_{i<j} s_{ij} L_{ij}\right)
  \left(\sum_{k<l} s_{kl} L_{kl}^{2}\right)
  -
  \sum_{i<j} L_{ij}
  \left(\sum_{k\ne i} s_{ik} L_{ik}\right)
  \left(\sum_{l\ne j} s_{jl} L_{jl}\right)
  \Bigg] \\
&\quad
  + \frac{1}{4}
    \sum_{i<j}\sum_{k<l} s_{ij}s_{kl}\,I_{ij,kl} +\frac{1}{2} \sum_i \left(\sum_{j \neq i} s_{ij} L_{ij} \right) \left(\sum_{\substack{j<k\\j,k \neq i}} s_{jk} L_{ij} L_{ik} \right).
\end{aligned}
\end{equation}
where $s_{ij}=-2 \alpha' S_{ij}$. One can compute the correction at the next order. Keeping only the leading transcendental functions we find
\begin{equation}
\mathcal{C}_2^{[6]}(S,z)=\frac{1}{2} \left(\mathcal{C}_1^{[3]}(S,z)\right)^2.
\end{equation}
This pattern continues for higher order corrections as well. The leading transcendental piece is always given by
\begin{equation}
\mathcal{C}_k^{[3k]}(S,z)=\frac{1}{k!} \left(\mathcal{C}_1^{[3]}(S,z)\right)^k.
\end{equation}
This result is valid for any multiplicity. For the special case of four points we take the four punctures at $(0,z,1,\infty)$ and introduce $S=s_{12}, T=s_{23}$ and $U=s_{13}$ with $S+T+U=0$. Denoting $\mathcal{C}_{1,4}^{[3]}(S,T;z,\bar z) \equiv \mathcal{C}_{ws}(S,T;z,\bar z)$ we obtain

\begin{equation}
\begin{aligned} \mathcal{C}_{ws}(S,T;z,\bar z)
={}& S^2 \left[
    \mathcal{L}_{000}(z)
    - \frac{1}{2}\bigl(\mathcal{L}_{001}(z)+\mathcal{L}_{100}(z)\bigr)
\right] 
+ T^2 \left[
    \mathcal{L}_{111}(z)
    - \frac{1}{2}\bigl(\mathcal{L}_{011}(z)+\mathcal{L}_{110}(z)\bigr)
\right] \\
&+ SU\,\mathcal{L}_{010}(z)
 + TU\,\mathcal{L}_{101}(z)
 + 2S^2\zeta(3).
\end{aligned}
\end{equation}
The full integrand for the $AdS$ amplitude which arises from the worldsheet computation is then
\begin{equation}
G_{ws}(S,T,z,\bar z) = U^2 \frac{A^{(0)}_{KN,4}(S)}{|z|^2|1-z|^2} e^{\frac{\alpha'}{R^2} \mathcal{C}_{ws}(S,T;z,\bar z)}
\end{equation}
up to contributions of lower transcendental weight at each order, which we have not computed. Note that we have reinstated the factor $U^2$, which arises from the pure spinor computation, upon integration by parts.

\section{Comparison with $AdS$ Virasoro-Shapiro}
Let us compare the result of the previous section to the $AdS$ Virasoro-Shapiro amplitude, computed in \cite{Alday:2023jdk,Alday:2023mvu}. We work with polarisation vectors such that $y_1=y_3$ and $y_2=y_4$. With this choice the full amplitude can be written as
\begin{equation}
{\cal A}_{AdS}^{(1)}(S,T) = U^4 \int d^2 z \mu(z,\bar z) \left[G^{(1)}(S,T;z) +|z|^2 G^{(1)}(U,T;\tfrac{1}{z})+|1-z|^2 G^{(1)}(S,U;\tfrac{z}{z-1})  \right]
\end{equation}
with $\mu(z,\bar z)= \frac{|z|^{-2S}|1-z|^{-2T}}{|z|^2|1-z|^2} $ and 
\begin{align}
G^{(1)}(S,T;z)
={}& -\frac{2S}{3(S+T)}\,\mathcal{L}_{000}(z)
     -\frac{2T}{3(S+T)}\,\mathcal{L}_{111}(z) 
  -\frac{S+5T}{6(S+T)}\,\mathcal{L}_{010}(z)
     \\
&    -\frac{5S+T}{6(S+T)}\,\mathcal{L}_{101}(z) +\frac{S-T}{3(S+T)}
     \Bigl[
       \mathcal{L}_{001}(z)+\mathcal{L}_{100}(z)
       -\mathcal{L}_{011}(z)-\mathcal{L}_{110}(z)
     \Bigr].\nonumber
\end{align}
This representation is not unique. Integrating by parts one can obtain equivalent expressions. For us the most useful representation is
\begin{align}
{\cal A}_{AdS}^{(1)}(S,T) = U^2 \int d^2 z \mu(z,\bar z) \Big( & U^2 G^{(1)}(S,T;z) +S^2 G^{(1)}(U,T;\tfrac{1}{z})+T^2 G^{(1)}(S,U;\tfrac{z}{z-1})\nonumber\\
 &+ \text{lower weight} \Big) 
\end{align}
The lower weight contributions can be computed, but they are not important for our purposes. Note that in this representation there are no powers of $S,T,U$ in the denominator. The three channels are now on equal footing and we can sum them. We find the remarkable result
\begin{equation}
U^2 G^{(1)}(S,T;z)
+ S^2 G^{(1)}\!\left(U,T;\tfrac{1}{z}\right)
+ T^2 G^{(1)}\!\left(S,U;\tfrac{z}{z-1}\right)=\mathcal{C}_{ws}(S,T;z,\bar z),
\end{equation}
a precise match with the worldsheet computation! This matching actually continues at higher order. In particular, at second order
\begin{equation}
U^2 G^{(2)}(S,T;z)
+ S^2 G^{(2)}\!\left(U,T;\tfrac{1}{z}\right)
+ T^2 G^{(2)}\!\left(S,U;\tfrac{z}{z-1}\right)=\frac{1}{2} \left(\mathcal{C}_{ws}(S,T;z,\bar z) \right)^2.
\end{equation}
From the explicit expression for $G^{(2)}(S,T;z)$ in \cite{Alday:2023mvu} we have checked that this equality indeed holds! This is highly non-trivial and it involves the matching of 64 degree four polynomials in $S,T$. At general order the prediction from the pure spinors worldsheet computation is
\begin{equation}
U^2 G^{(k)}(S,T;z)
+ S^2 G^{(k)}\!\left(U,T;\tfrac{1}{z}\right)
+ T^2 G^{(k)}\!\left(S,U;\tfrac{z}{z-1}\right)=\frac{1}{k!} \left(\mathcal{C}_{ws}(S,T;z,\bar z) \right)^k .\label{highrelation}
\end{equation}
\section{Discussion}

In this letter we showed how $AdS$ string amplitudes around flat space arise from the pure spinor worldsheet theory on $AdS_5 \times S^5$, for general multiplicity and arbitrary order in the curvature expansion. The worldsheet computation predicts a precise leading transcendental term in an integrand representation where no unphysical poles are present. The full $AdS$ amplitude will also contain lower transcendental terms, which we did  not compute. These will arise when including various effects, such as quantum worldsheet corrections to the OPE coefficients and $AdS$ corrections to the vertex. In performing the pure spinor computation around flat space, it is crucial to choose the right representation for the vertex operators. This motivated the choice of the (AdS analog of) the Harnad-Shnider gauge. Using this gauge will be crucial in matching lower transcendental terms. Alternatively, at a given order in the curvature expansion one could use string field theory, as done very recently for scaling dimensions in the beautiful paper \cite{Cho:2026kue}. In matching the worldsheet results to the AdS Virasoro-Shapiro amplitude in the representation of \cite{Alday:2023mvu}, the striking prediction (\ref{highrelation}) arises. This prediction, for example, explains exponentiation in the high energy limit \cite{Alday:2023pzu}, however, (\ref{highrelation}) holds for all $z$.  One can ask how powerful this constraint is. For $k=1$ the original ansatz has seven undetermined coefficients. Of those, four are fixed by (\ref{highrelation}). At $k=2$ there are 77 coefficients. The relations  (\ref{highrelation}) fix 40 independent combinations. Note that our computation does not depend very much on the details of the pure spinor description, but rather its bosonic truncation. As such, we expect (\ref{highrelation}) to be quite universal and to apply to other backgrounds as well, at least for the highest transcendental piece. Indeed, we have checked that this is the case for the first curvature corrections in various closed string amplitudes with pure RR-backgrounds found in the literature. These include the dilaton amplitude in pure RR $AdS_3 \times S^3 \times M_4$ \cite{Chester:2024wnb} and all tensor structures in the type-IIA $AdS_4 \times CP^3$ amplitude \cite{Chester:2024esn}. Finally, our result provides, for arbitrary multiplicity, the full contribution at leading weight. It would be very interesting to test this for five points and higher. While the building blocks for higher point amplitudes have been studied in \cite{Nocchi:2026yms}, the present paper gives the first results of its kind in this direction.

\section*{Acknowledgements}
We would like to thank Shai Chester, Thiago Fleury, Lucas Martins, Vito Pellizzani,  Rodrigo Pitombo and Aurélie Strömholm Sangaré for discussions on related issues. LFA is supported by the STFC grant ST/T000864/1. TH is supported by the STFC grant ST/X000591/1. LFA thanks the Kavli Institute for Theoretical Sciences, University of Chinese Academy of Sciences, Beijing, where part of this work was done for the warm hospitality. For the purpose of open access, the authors have applied a CC BY public copyright licence to
any Author Accepted Manuscript (AAM) version arising
from this submission.

\appendix

\section{Vertex operators in Harnad-Shnider gauge}
\label{vertex_appendix}

The unintegrated vertex operator of the half-BPS state of dimension $\Delta$, with boundary point $P$ and polarisation $y$, has the form \cite{Fleury:2026xpg}
\begin{equation}
V = \frac{(y \cdot Y)^{\Delta}}{(-2 P \cdot X)^{\Delta}} \sum_{m} V_m,
\label{Vgeneral}
\end{equation}
where $(X,Y) \in AdS_5 \times S^5$ and $V_m$ contains $m$ fermions and two pure spinors. The boundary data enters only through the two tangent vectors
\begin{equation}
\tilde X = - \frac{P}{P \cdot X} - X,~~~~\tilde Y = \frac{y}{y \cdot Y} - Y,~~~~\tilde X \cdot X = \tilde Y \cdot Y=0,~~~~\tilde X^2 = 1,~~~~\tilde Y^2=-1.
\end{equation}
Their sum $n = \tilde X + \tilde Y$ is a ten-dimensional null vector which has the interpretation of the momentum of the state at the bulk point.

The vertex is defined only up to BRST exact terms, $V \to V + Q \Omega$. Amplitudes do not depend on this choice, but the expansion around flat space does, and for a generic representative the flat space limit is not reached term by term. In flat space the natural choice is the Harnad-Shnider gauge $\theta^\alpha A_\alpha=0$ \cite{Harnad:1985bc}, in which the $\theta$ expansion of the vertex is fixed uniquely in terms of the polarisations and the momentum \cite{Policastro:2006vt,Lee:2015upy}. In this appendix we describe its analogue on $AdS_5 \times S^5$. The result is simple to state. The gauge fixes the vertex uniquely, and the terms of highest degree in $\Delta$ form the flat space vertex in Harnad-Shnider gauge, with momentum $\Delta\, n$ and the graviton polarisation $h_{mn}$ given in (\ref{V2gamma}) below. This is what leads to (\ref{Vleading}) in the main text. In the rest of this appendix we sketch the construction. We set $R=1$ and restore it at the end.

We use the left- and right-moving variables $\theta_L,\theta_R,\lambda_L,\lambda_R$ of \cite{Fleury:2026xpg,Alday:2026xfe}, which can be expressed both as $4 \times 4$ matrices of $SU(2,2)\times SU(4)$ and, in the local frame at the bulk point $(X,Y)$, as ten-dimensional Weyl spinors of the same chirality, with $\lambda_L \gamma^m \lambda_L = \lambda_R \gamma^m \lambda_R=0$ (see \cite{Alday:2026xfe}). The BRST operator can be split into two terms,
\begin{equation}
Q = Q_- + Q_+,~~~~Q_- = \lambda_L \frac{\partial}{\partial \theta_L} + \lambda_R \frac{\partial}{\partial \theta_R},
\end{equation}
where $Q_-$ lowers the number of fermions by one and $Q_+$ raises it by one. $Q_-$ is the flat space BRST operator at zero momentum. $Q_+$ contains the action on the bulk point and on the wave function, and the dimension enters only through the latter,
\begin{equation}
Q_+ = Q_+^{(0)} + \Delta\, \omega,~~~~\omega = - \frac{1}{8} \left( \lambda_- \gamma^m \theta_+ \right) n_m,~~~~\lambda_- = \lambda_L - i \lambda_R,~~~\theta_+ = \theta_L + i \theta_R.
\label{Q1split}
\end{equation}
The term $\Delta\, \omega$ is the momentum term of the flat space BRST operator for a plane wave of null momentum $\Delta\, n$, while $Q_+^{(0)}$ is due to the curvature and the five-form flux and is absent in flat space. BRST closure $QV=0$ then reads $Q_- V_{m+2} + Q_+ V_m = 0$ at each order in the fermions, which determines $V_{m+2}$ from $V_m$ up to $Q_-$-closed terms.

The operator
\begin{equation}
K = \theta_L \frac{\partial}{\partial \lambda_L} + \theta_R \frac{\partial}{\partial \lambda_R},~~~~\{Q_-,K\} = N,
\end{equation}
with $N$ the total number of $\theta$'s and $\lambda$'s, inverts $Q_-$. In flat space, where the vertex is a product of open string vertices $V_L V_R$, the Harnad-Shnider gauge for both factors is $K V_L=0=K V_R$ \cite{Grassi:2004ih}. On $AdS_5 \times S^5$ the vertex also has terms that are quadratic in $\lambda_L$ or $\lambda_R$, and the pure spinor constraint becomes relevant: $V$ is a function on the pure spinor cone only, while $K$ differentiates in directions that leave the cone. A derivative with respect to the pure spinor that is well defined on the cone is the operator $Z^{(d)}$ of \cite{Alday:2026xfe}, which acts on polynomials $h^\mu$ of degree $d$ in a pure spinor $\lambda$ as $Z^{(d)}[h]=\partial_\mu h^\mu-\frac{1}{4(d+2)}(\gamma^m\lambda)_\mu \gamma_m^{\alpha\beta}\partial_\alpha\partial_\beta h^\mu$ and maps the ideal generated by $\lambda \gamma^m \lambda$ into itself. We use it in place of the derivative in $K$,
\begin{equation}
K_Z V = Z_L \big[ \theta_L^\mu V \big] + Z_R \big[ \theta_R^\mu V \big] = K V - \sum_{s=L,R} \frac{1}{4(d_s+2)} \left( \lambda_s \gamma^m \theta_s \right) \Big( \frac{\partial}{\partial \lambda_s} \gamma_m \frac{\partial}{\partial \lambda_s} \Big) V,
\label{KZ}
\end{equation}
where $Z_s$ is $Z$ for $\lambda_s$ and $d_s$ is the degree of $V$ in $\lambda_s$. On functions that are linear in $\lambda_L$ and in $\lambda_R$, as in flat space, $K_Z=K$. The gauge condition is
\begin{equation}
K_Z V = 0
\label{HSgauge}
\end{equation}
on the cone. There $K_Z$ is the adjoint of $Q_-$ with respect to a positive definite inner product, so the Hodge decomposition applies. Every BRST class has a representative satisfying (\ref{HSgauge}), and the remaining gauge parameters $\Omega$ are in the cohomology of $Q_-$, which consists of the parameters of supergravity gauge transformations only. They act on $V_2$, and we fix them by requiring that $V_2$ does not depend on the boundary point $P$. With this the vertex is fixed uniquely, up to its normalisation.

The lowest terms follow directly from the gauge condition. A function of the pure spinors alone that is annihilated by $K_Z$ vanishes on the cone, so $V_0=0$. Closure then requires $Q_- V_2=0$ on the cone, so $V_2$ is in the cohomology of $Q_-$. As in flat space, it is the product of a left- and a right-moving vector, contracted with a tensor $h_{mn}$. This tensor is fixed, up to the normalisation, by closure at five fermions and by the requirement that it does not contain $\tilde X$. We find
\begin{equation}
\begin{aligned}
V_2 ={}& \frac{1}{16} \Big( \text{Tr}\big(X \Lambda_L \tilde Y \Lambda_R X \Theta_R \tilde Y \Theta_L\big) + \text{Tr}\big(X \Lambda_L \tilde Y \Theta_R X \Lambda_R \tilde Y \Theta_L\big) \\
&\quad + \text{Tr}\big(X \Lambda_L Y \Theta_L X \Lambda_R Y \Theta_R\big) + \text{Tr}\big(X \Lambda_L Y \Theta_L X \Theta_R Y \Lambda_R\big) \Big)
\end{aligned}
\label{V2chain}
\end{equation}
in the notation of \cite{Alday:2026xfe}, where $\Lambda_{L,R}$ and $\Theta_{L,R}$ denote $\lambda_{L,R}$ and $\theta_{L,R}$ written as $4 \times 4$ matrices with one index of $SU(2,2)$ and one of $SU(4)$. Equivalently, in ten-dimensional notation,
\begin{equation}
V_2 = \frac{1}{4} h_{mn} \left( \lambda_L \gamma^m \theta_L \right) \left( \lambda_R \gamma^n \theta_R \right),~~~~h_{mn} = \frac{1}{8} \left( g^{A}_{mn} - g^{S}_{mn} - 2\, \tilde Y_m \tilde Y_n \right),
\label{V2gamma}
\end{equation}
where $g^A$ and $g^S$ are the projections of the metric on the tangent spaces of $AdS_5$ and $S^5$. This is the flat space graviton vertex in Harnad-Shnider gauge, with a polarisation $h_{mn}$ that is the metric fluctuation of the supergravity mode dual to the half-BPS operator \cite{Kim:1985ez,Lee:1998bxa}, in the gauge in which it has no components along $\tilde X$. $V_2$ is the same for all $\Delta$. The higher order terms follow from closure and (\ref{HSgauge}) by a recursion. For the components with one $\lambda_L$ and one $\lambda_R$ it reads
\begin{equation}
V_{m+2} = - \left( m+4-M_L-M_R \right)^{-1} K_Z \left( Q_+ V_m \right),~~~~M_s = \frac{1}{8} \left( \lambda_s \gamma^m \theta_s \right) \Big( \frac{\partial}{\partial \lambda_s} \gamma_m \frac{\partial}{\partial \theta_s} \Big),
\label{HSrecursion}
\end{equation}
with $s=L,R$. The operators $M_s$ are the last term of (\ref{KZ}) acting on $Q_- V_{m+2}$, so that $K_Z Q_- V_{m+2} = (m+4-M_L-M_R) V_{m+2}$ in the gauge (\ref{HSgauge}). Similar formulas hold for the components with two pure spinors of the same type, which are absent in flat space for transverse polarisations. The operators $M_s$ commute with the Lorentz group and the eigenvalues of $M_L+M_R$ are smaller than $m+4$ for $m \geq 4$, so the inverse exists. For $m=2$ it does not exist on a single component, the Ramond-Ramond bispinor, which is in the cohomology of $Q_-$; its coefficient is fixed by closure at the next order. We have constructed $V_m$ in this way up to $m=8$ for general $\Delta$, and checked that the result is BRST equivalent to the vertex of \cite{Fleury:2026xpg}. In contrast to the latter it has no poles in $y \cdot Y$ at small $\Delta$, since $(y \cdot Y)^\Delta V_2$ is a polynomial in $y$ and the operators in the recursion do not contain $y$.

Let us now turn to the flat space limit. Each step of the recursion (\ref{HSrecursion}) applies either $\Delta\, \omega$ or the curvature term $Q_+^{(0)}$ of (\ref{Q1split}). The terms obtained from $\omega$ alone are those of highest degree in $\Delta$. They satisfy the flat space equations with momentum $\Delta\, n$ in Harnad-Shnider gauge and form the type IIB vertex in flat space \cite{Grassi:2004ih,Policastro:2006vt}, the product of two super Yang-Mills superfields in Harnad-Shnider gauge \cite{Lee:2015upy}, with the products of their polarisations replaced by $h_{mn}$ of (\ref{V2gamma}) and by the Ramond-Ramond bispinor that accompanies it. We have verified this for all components up to $m=8$. The terms of lower degree in $\Delta$ are curvature corrections, and a term of degree $j$ in $\Delta$ is of degree at most $j$ in $\tilde X$. In the amplitudes of the main text only the leading power of $\tilde X$ contributes to the maximally transcendental pieces that we compute. We use (\ref{Vleading}) for the vertex, which can be obtained by acting with covariant derivatives in $X$ on both sides of (\ref{schwinger}).

The integrated vertex $U$ follows from $V$ by the descent equations \cite{Chandia:2013kja}. It is a sum over pairs of a holomorphic and an antiholomorphic current,
\begin{equation}
U = \sum_{{\cal J}, \bar{\cal J}} {\cal J} \bar{\cal J} \, U_{{\cal J} \bar{\cal J}} (X,Y,\theta),~~~~{\cal J} \in \{ \Pi^m, d_\alpha, N^{mn}, \partial \theta_L \},
\end{equation}
with the bosonic current $\Pi^m$, the fermionic current $d_\alpha$ and the Lorentz current $N^{mn}$ of the pure spinors, and similarly for $\bar{\cal J}$. In the gauge (\ref{HSgauge}) the integrated vertex has the same structure as $V$. The lowest component is $U = h_{mn} \Pi^m \bar \Pi^n + \ldots$ for all $\Delta$, with the same $h_{mn}$ as in (\ref{V2gamma}), and in every component that we computed the part of highest degree $d$ in $\tilde X$ is $(\Delta)_d$ times the corresponding component of the flat space integrated vertex, so that (\ref{Vleading}) holds for $U$ as well, with
\begin{equation}
U^{flat} = \left( \Pi^m A_m + d_\alpha W^\alpha + \frac{1}{2} N^{mn} F_{mn} \right) \otimes \left( \bar \Pi^m \tilde A_m + \tilde d_{\alpha} \tilde W^{\alpha} + \frac{1}{2} \bar N^{mn} \tilde F_{mn} \right)
\end{equation}
built from the same superfields in Harnad-Shnider gauge. Here we omitted the terms with $\partial \theta_L$ and $\bar \partial \theta_R$, which do not contribute at leading order in the curvature expansion, since in flat space these currents have nothing to contract with.

\section{Flat space amplitude}
\label{flat_amp_appendix}

Here we collect the result for the four point supergraviton amplitude in type II string theory in flat space. We choose the momenta and polarisations such that they span two perpendicular planes. Up to a proportionality factor, the amplitude is given by
\begin{equation}
{\cal A}^{(flat)}(S,T) = {\cal K}_\perp \frac{1}{U^2} \int d^2 z \frac{|z|^{-2\alpha' S} |1-z|^{-2\alpha' T}}{|z|^2|1-z|^2}
\end{equation}
with ${\cal K}_\perp=\left(T U y_{12} y_{34} + S T y_{13} y_{24} + S U y_{14} y_{23} \right)^2$, $y_{ij}=y_i \cdot y_j$ and $S+T+U=0$. The polarisation dependence is controlled by $ {\cal K}_\perp$ which is fixed by supersymmetry. We can use this symmetry to furthermore fix
\begin{equation}
y_1 = y_3,~~~y_2=y_4,~~~y_{12}=1.
\end{equation}
With this choice ${\cal K}_\perp=U^4$ and we obtain
\begin{equation}
{\cal A}_{pol}^{(flat)}(S,T) =U^2 \int d^2 z \frac{|z|^{-2\alpha' S} |1-z|^{-2\alpha' T}}{|z|^2|1-z|^2}
\end{equation}
This polarisation choice leads to an integrand polynomial in $U$. As is well known from the flat space computation, by integration by parts we can choose different representatives for the integrand, all of them leading to the same integral. 

Given the vertex operators constructed in appendix \ref{vertex_appendix} one can compute the four point amplitude in the flat space limit. In the polarisation chosen above we obtain
\begin{equation}
{\cal A}^{pure}_{pol}(S,T) =  \int d^2 z |z|^{-2\alpha' S}|1-z|^{-2\alpha' T} h(S,T,z,\bar z)   
\end{equation}
with 
\begin{equation}
|z|^2 |1-z|^2 h(S,T,z,\bar z)
= U^2
+ \frac{1}{5760}\left[
    635\,\lvert S+Uz\rvert^2
    +298\left(\lvert T+Uz\rvert^2-(S-T)^2\right)
  \right].
\end{equation}
One can explicitly check that the integrated amplitudes agree, so that we can move between their integrands via integration by parts. 

\section{Quartic vertex}
\label{quartic_appendix}
The pure spinor action for superstrings on $AdS_5 \times S^5$ contains in particular the bosonic action for $AdS$, given in our conventions by
\begin{equation}
S = \frac{1}{\pi \alpha'} \int d^2 u \partial X(u) \cdot \bar \partial X(u),~~~X(u)^2=-R^2.
\end{equation}
Given a fixed bulk zero mode $X$, we introduce non-zero mode tangent fluctuations $\xi(u)$ by
\begin{equation}
X(u)= X \sqrt{1+\frac{\xi(u)^2}{R^2}}+\xi(u),~~~ X \cdot \xi(u) =0
\end{equation}
The induced metric is then 
\begin{equation}
dX \cdot dX = d\xi \cdot d\xi - \frac{(\xi \cdot d\xi)^2}{R^2+\xi^2}.
\end{equation}
We can separate the action into a free part and an interacting part. The free action and leading propagator are
\begin{equation}
S_0 = \frac{1}{\pi \alpha'}\int d^2 u \partial\xi \cdot \bar \partial \xi,~~~ \langle \xi^A(u) \xi^B(v) \rangle_0 = -\frac{\alpha'}{2} \Pi_X^{AB} \log |u-v|^2, 
\end{equation}
with $\Pi_X^{AB}= \eta^{AB} + \frac{X^A X^B}{R^2}$. The extra term in the OPE is needed for consistency with the constraint $X \cdot \xi(u)=0$. The interaction term to leading order is
\begin{equation}
S_4 =- \frac{1}{\pi \alpha' R^2}\int d^2 u (\xi \cdot \partial \xi)(\xi \cdot \bar \partial \xi). 
\end{equation}
Let us now consider the product $K= \prod_i :e^{2 t_i P_i \cdot \xi(z_i)}: $, which arises from the bosonic $AdS$ non-zero modes of the product of vertex operators. The contraction of one field $\xi^A(u)$ at $u$ gives
\begin{equation}
\frac{\langle \xi^A(u) K\rangle_0}{\langle K\rangle_0} = -\alpha' \sum_i t_i (\Pi_X P_i)^A \log|u-z_i|^2.
\end{equation}
For the quartic vertex it is convenient to define
\begin{equation}
C(u) = \sum_{i<j} t_i t_j P_{ij} \ell_i \ell_j - \frac{1}{R^2} \left(\sum_i t_i P_i \cdot X \ell_i \right)^2,~~~\ell_i= \log|u-z_i|^2,
\end{equation}
in terms of which the local quartic vertex gives
\begin{equation}
\frac{\langle :(\xi \cdot \partial \xi)(\xi \cdot \bar \partial \xi):(u) K \rangle_0}{\langle K \rangle_0} = \frac{ \alpha'^4}{4} \partial C(u) \bar \partial C(u)
\end{equation}
Writing $C(u) = \sum_{i \leq j} c_{ij} \ell_i \ell_j$ the interaction vertex is then given by
\begin{equation}
\frac{\langle - S_4 K \rangle_0}{\langle K \rangle_0} \equiv \frac{\alpha'}{R^2} {\cal V}^{quartic} = \frac{\alpha'^3}{4R^2} \sum_{i \leq j} \sum_{k \leq l} c_{ij} c_{kl} I_{z_i z_j,z_k z_l}
\end{equation}
where we have defined the family of integrals
\begin{equation}
I_{ab,cd} = \frac{1}{\pi} \int d^2u Re\left[ \partial(\ell_a \ell_b) \bar \partial(\ell_c \ell_d) \right],~~~\ell_a = \log |u-a|^2
\end{equation}
This is exactly the type of integrals studied by Vanhove-Zerbini \cite{Vanhove:2018elu}. They produce single-valued multiple polylogarithms of weight three. We can solve them assuming all punctures are different. Coincident limits are given by a standard regularisation procedure, see \cite{Vanhove:2018elu}. Let ${\cal L}^{\infty}_{x_1 \cdots x_k}(u)$ denote the single-valued hyperlogarithms with base point at infinity, such that
\begin{equation}
\partial_u {\cal L}^{\infty}_{x w}(u) = \frac{{\cal L}^{\infty}_{w}(u)}{u-x},~~~{\cal L}^{\infty}_{x}(u)  = \log |u-x|^2.
\end{equation}
with $\lim_{|u| \to \infty} {\cal L}^{\infty}_{x_1 \cdots x_n}(u) - \frac{1}{n!}(\log|u|^2)^n=0$. Then we find\footnote{Up to a constant, divergent contribution which cancels out in the total answer.}
\begin{equation}
I_{ab,cd} = -Re \sum_{x,x',y,y'} \left(  {\cal L}^{\infty}_{x x' y'}(y)+ {\cal L}^{\infty}_{x y' x'}(y)  \right)
\end{equation}
where $x \neq x' \in \{a,b\}$ and $y \neq y' \in \{c,d\}$. For the particular case of four punctures at $(0,z,1,\infty)$ and to leading order in $1/R^2$ we obtain
\begin{equation}
\begin{aligned}
  2{\cal V}^{quartic}_4
={}& 2\Sigma_{12}^{\,2}\,\mathcal{L}_{000}
   + 2\Sigma_{23}^{\,2}\,\mathcal{L}_{111}
+ \,\Sigma_{12}
   \bigl(\Sigma_{23}-\Sigma_{13}\bigr)
   \bigl(\mathcal{L}_{001}+\mathcal{L}_{100}\bigr) \\
&+\,\Sigma_{23}
   \bigl(\Sigma_{12}-\Sigma_{13}\bigr)
   \bigl(\mathcal{L}_{011}+\mathcal{L}_{110}\bigr)
+ 2\Bigl[\Sigma_{12}^{\,2}
   + \bigl(\Sigma_{23}+\Sigma_{13}\bigr)^2\Bigr]\,\zeta(3).
\end{aligned}
\end{equation}
where $\Sigma_{ij} = 2 \alpha' t_i t_j P_i \cdot P_j$ and $\mathcal{L}_{w}$ are the usual SVMPLs with base point at zero and evaluated at $z$. 

\section{Puncture corrections}
\label{puncture_appendix}

Let us now discuss a second type of corrections, associated to each puncture. Consider the exponential of each vertex operator $e^{2 t_a P_a \cdot X(z_a)}$ and expand in the non-zero mode tangent fluctuations to the next order $X^A(z)= X^A+ \xi^A(z)+ \frac{X^A }{2R^2} \xi(z) \cdot \xi(z) + \cdots$. We then have
\begin{equation}
2 t_a P_a \cdot X(z_a)= 2 u_a + 2 t_a P_a \cdot \xi_a + \frac{u_a}{R^2} \xi_a^2+\cdots,~~~ u_a = t_a P_a \cdot X.
\end{equation}
with $\xi_a=\xi(z_a)$. Considering the product of vertex operators and expanding at large $R$, each puncture produces a term of the form
\begin{equation}
\frac{u_a}{R^2} :\xi_a^2 e^{2 t_a P_a \cdot \xi_a}: \prod_{m \neq a} :e^{2 t_m P_m \cdot \xi_m}:
\end{equation}
This leads to a contribution proportional to
\begin{equation}
\frac{\langle \xi_a^2  K \rangle_0}{\langle K \rangle_0}= \alpha'^2 \sum_{b,c \neq a}t_b t_c\left(P_b \cdot P_c+ \frac{(P_b \cdot X)(P_c \cdot X)}{R^2} \right)L_{ab} L_{ac}
\end{equation}
where $\xi_a^2$ is not contracted with its own exponential and we have introduced $L_{ab}=\log|z_a-z_b|^2$.  At the relevant order in $1/R^2$ we can drop the second term. We then get the correction $\frac{\alpha'}{R^2} {\cal V}^{punct.}$ with

\begin{equation}
{\cal V}^{punct.} = - \alpha' \sum_a u_a \sum_{\substack{b<c \\ b,c \neq a}} t_b t_c P_{bc} L_{ab} L_{ac} = -\alpha' \sum_a t_a P_a \cdot X \sum_{\substack{b<c \\ b,c \neq a}} t_b t_c P_{bc} L_{ab} L_{ac}.
\end{equation}

\bibliographystyle{JHEP}
\bibliography{VS_WS}
\end{document}